\documentclass[12pt,notitlepage]{article}
\usepackage{amsmath,amssymb,amsthm,setspace,mathpazo,natbib,appendix,xcolor,needspace}
\usepackage[breaklinks=true,hypertexnames=false,colorlinks,linkcolor=blue,citecolor=blue,urlcolor=blue]{hyperref}

\newtheorem{theorem}{Theorem}

\newtheorem{corollary}{Corollary}
\theoremstyle{definition}
\newtheorem{definition}{Definition}
\newtheorem{example}{Example}
\newtheorem{remark}{Remark}

\numberwithin{equation}{section}
\hypersetup{pdftitle={Mutual Best in School Choice: Impossibility Results},
 pdfauthor={Xiang Han and Qianfeng Tang}}
\newcommand{\emp}{\emptyset}
\newcommand{\B}[1]{\mathbf{#1}}
\begin{document}
\title{\vspace{-2.8cm}Mutual Best in School Choice:\\Impossibility Results\thanks{\noindent We gratefully acknowledge the assistance of ChatGPT
		(Astra 6.2) in identifying the counterexample underlying
		Theorem 1 and developing the initial arguments of its
		proof. We verified the arguments and rewrote the proof.
		All errors are our own.}}
\author{Xiang Han\thanks{E-mail:
		\texttt{han.xiang@sufe.edu.cn}}
	\qquad
	Qianfeng Tang\thanks{E-mail:
		\texttt{tang.qianfeng@sufe.edu.cn}}\\[.5em]
	{\small\itshape School of Economics, Shanghai University of
		Finance and Economics}}
\date{December 30, 2026}
\maketitle
	\begin{abstract}
	\noindent The leading Pareto efficient and strategy-proof
	mechanisms for allocating indivisible objects are based
	on ownership rights and trading, and typically proceed by
	iteratively assigning agents their first remaining choices. We show that, in priority-based allocations, a similar approach based
	on admission guarantees cannot in general retain these
	desirable properties. In school choice, mutual best requires
	that a student receive her first choice whenever her
	priority rank there is within quota. We generalize mutual
	best to groups of students who can jointly guarantee their
	first choices and show that it is incompatible in general
	with Pareto efficiency and strategy-proofness. We further show that respecting mutual best iteratively
	is incompatible in general with group strategy-proofness,
	even without requiring Pareto efficiency.
\end{abstract}



\section{Introduction}

The leading Pareto efficient and strategy-proof mechanisms for
allocating indivisible objects share a recursive structure
\citep{Svensson,Papai,PU}. Typically, a group of agents is identified
and assigned their first choices, these agents are removed together
with their objects, and the procedure is repeated in the remaining
problem. This approach has been particularly fruitful in the design
of trading mechanisms based on ownership rights.

In school choice, priorities are used to govern admissions rather
than to determine ownership of seats. On acyclic priority
structures, a similar recursive approach is available
\citep{Ergin,RTZ}. In general, however, no school choice mechanism
is stable, Pareto efficient and strategy-proof \citep{AS,Ergin}.
If we insist on Pareto efficiency and strategy-proofness, whose
priority must we be prepared to violate? In particular, can we
always assign a group of students to their first choices whenever
they can jointly guarantee these choices by virtue of their priorities?  We give a negative answer, revealing important
limitations of this approach to mechanism design in
many-to-one allocation problems.

Suppose student 1 ranks school $a$ first. School $a$ has two seats.
If $a$ ranks 1 first or second, there is a seat for her at $a$
regardless of the preferences of the other students. It is
natural to assign 1 to $a$. More generally, \emph{mutual best}
(MB) respects this \emph{individual guarantee}: a student is
assigned to her first choice whenever her priority rank there
is within the school's quota.

Now suppose that the priority lists at $a$ and $b$ and the
first choices of students 1 and 2 are as follows. School
$a$ has two seats and school $b$ has one seat.
\[
\renewcommand{\arraystretch}{.8}
\begin{array}{cc}
	\succ_a & \succ_b \\ \hline
	\B3 & \B1 \\
	\B2 & 2 \\
	1   & 3 \\ \hline
	1   & 2
\end{array}
\]
The students within each school's quota are in boldface,
and the bottom row presents the first-choice applications
of 1 and 2. Neither 1 nor 2 can guarantee her first choice on
her own. Can they do so together? If 2 applies to $b$,
there is a seat at $a$ for 1 even if 3 applies to $a$.
It is precisely because 1 applies to $a$ that 2 is admitted
to $b$.

Students 1 and 2 form what \citet{RTZ} call a
\emph{top fair set} (TFS). More generally, a group is a TFS
if each member is within quota at her first choice when
we count all outsiders and all members who rank that school
first. If the members apply to their first choices, each
is within quota among the applicants at her first choice,
regardless of where outsiders apply. This is a
\emph{group guarantee}.

\emph{Generalized mutual best} (GMB) requires that each
member of a TFS receive her first choice. For a singleton
TFS, this is precisely MB. The rationale for MB extends
naturally to GMB: if the members of a TFS apply to their first choices,
each is within quota among the applicants at her first
choice, regardless of where outsiders apply. We therefore regard GMB as a basic requirement for priority-based allocation.

Our first impossibility result (\autoref{thm:main}) shows that, on some many-to-one priority
structures, GMB is incompatible with Pareto efficiency and
strategy-proofness. The conflict arises even though an efficient
assignment satisfying GMB exists at every preference profile.
In contrast, with one seat per school, the top trading cycles
(TTC) mechanism of \citet{AS} satisfies GMB on every priority structure
\citep{RTZcore}. 

This impossibility result has an important
implication for the design of mechanisms in many-to-one
allocation problems: we cannot in general assign even the
members of a TFS in the given problem their first choices and
then complete the assignment in a Pareto efficient and
strategy-proof manner. It also implies that every Pareto
efficient and strategy-proof mechanism must, on some priority
structures, give rise to justified envy by a member of a TFS
at her first choice.

MB itself is compatible with Pareto efficiency and group
strategy-proofness. Can we respect individual guarantees
iteratively while retaining group strategy-proofness?
Once a student \emph{clinches} her first choice and leaves
with her seat, another student may be able to clinch her
first remaining choice. Morrill's Clinch and Trade mechanism
exhausts this \emph{iterative clinching} procedure before
any trading and is Pareto efficient and strategy-proof
\citep{Morrill}. Our second impossibility result
(\autoref{thm:clinch}) shows that, on some priority
structures, every strategy-proof extension of iterative
clinching is bossy: a student can change the assignments
of other students by changing her report while keeping
her own assignment. Thus no group strategy-proof extension
exists on such structures, regardless of efficiency.

Taken together, our results reveal important limitations
of using priority-based admission guarantees to construct
mechanisms. These limitations arise both when honoring
group guarantees in the given problem and when honoring
individual guarantees iteratively. Thus the recursive
approach to mechanism design based on ownership rights
cannot in general be extended to priority
structures, even if we relax the stability requirement to protect only these guarantees.

Our results also bear on the literature on the conflict between
efficiency and stability. One strand of this literature asks
whether we can improve upon deferred acceptance (DA) without
sacrificing strategy-proofness \citep{APR,Kesten,AM}. GMB protects
only certain first-choice assignments under DA and allows other
students to be worse off. Another strand compares mechanisms by
their instances of justified envy \citep{ACPRT,DE}. Such comparisons
ask whether some violations can be eliminated without introducing
others. We ask whether a specified class of priority claims can
always be honored, even if other violations are allowed. We
further discuss these connections in the main text.

The rest of the paper is organized as follows.
\autoref{sec:model} presents the model and priority guarantees.
\autoref{sec:main} establishes the impossibility result for generalized mutual best.
\autoref{sec:clinch} establishes the impossibility result for iterative mutual best. \autoref{sec:discussion} discusses recursive mechanisms based on priorities and justified envy minimality. 

\section{Preliminaries}\label{sec:model}

\subsection{Model}

Let $I=\{1,\ldots,n\}$ be the
set of students and $S$ the set of schools. Each school $s$ has a
quota $q_s\geq 1$ and a strict priority list $\succ_s$ over $I$.
All students are acceptable to every school. We write $i\succ_s j$
if $i$ has higher priority than $j$ at $s$. Let
$r_s(i)=|\{j\in I:j\succ_s i\}|+1$ be the priority rank of $i$ at $s$.
The sets of students and schools, the priority lists
$\succ=(\succ_s)_{s\in S}$, and the quotas $q=(q_s)_{s\in S}$
constitute a \emph{priority structure} $(I,S,\succ,q)$.
We suppress $I$ and $S$ in the notation when no confusion may arise.

Each student $i$ has a strict preference $P_i$ over $S\cup\{\emp\}$,
where $\emp$ is the null school with unlimited quota. Let $R_i$ be the
associated weak preference. School $s$ is \emph{acceptable} to $i$ if
$sP_i\emp$. Write $P=(P_i)_{i\in I}$ and let $t_i(P)$ denote $i$'s
first choice in $S\cup\{\emp\}$. A priority structure together with a
preference profile defines a \emph{school choice problem}
$(\succ,q;P)$.

An \emph{assignment} is a mapping $\mu:I\to S\cup\{\emp\}$ such that
$|\mu^{-1}(s)|\leq q_s$ for each $s\in S$. Student $i$ is unassigned
if $\mu(i)=\emp$. An assignment $\mu$ is \emph{Pareto efficient} at
$P$ if there is no assignment $\mu'$ such that $\mu'(i)R_i\mu(i)$
for every $i\in I$ and $\mu'(j)P_j\mu(j)$ for some $j\in I$.
In particular, a Pareto efficient assignment is individually rational
and nonwasteful. That is, no student receives an unacceptable school
and no student prefers a school with a vacant seat to her assignment.
Student $i$ has \emph{justified envy} at $s \in S$ if $sP_i\mu(i)$ and
$i\succ_s j$ for some $j$ with $\mu(j)=s$. An assignment is
\emph{stable} if it is individually rational, nonwasteful, and
no student has justified envy \citep{BS,AS}.

Fix a priority structure $(\succ, q)$. A \emph{mechanism} $\varphi$
selects an assignment $\varphi(P)$ for each preference profile $P$.
A mechanism is \emph{Pareto efficient} if it selects a
Pareto efficient assignment at each profile. It is
\emph{strategy-proof} if, for each $P$, each $i\in I$ and each
$P'_i$, $\varphi(P)(i) R_i \varphi(P'_i,P_{-i})(i)$.

Two mechanisms are well known in the literature. Under the
student-proposing \emph{deferred acceptance} mechanism (DA) of
\citet{GS}, each student applies in the order of her preference. From its
new and previously held applications,
each school keeps those with the highest priorities up to its
quota and rejects the others. A rejected student applies to her next choice
or leaves unassigned upon reaching $\emp$. When there are no more
rejections, tentative acceptances become final. DA selects the
student-optimal stable assignment and is strategy-proof
\citep{GS, DF,Roth}.

Under the \emph{top trading cycles} (TTC) mechanism of \citet{AS}, each student points to her first remaining choice and each school points to its highest-priority remaining student. Students in cycles leave
with the seats they point to. Those pointing to $\emp$ leave
unassigned. Remove schools with no remaining seats and repeat.
The TTC mechanism is Pareto efficient and strategy-proof.

\subsection{Mutual best and generalized mutual best}

We begin with the single-student case. If a student is among the first $q_s$
students at her first choice $s$, she should be guaranteed a seat there
regardless of where the other students apply.

\begin{definition}[Mutual best]\label{def:mb}
An assignment $\mu$ satisfies \emph{mutual best} (MB) at
$(\succ,q;P)$ if, for every student $i$ and school $s\in S$,
\[
              t_i(P)=s \text{\ and\ } r_s(i)\leq q_s \quad\Longrightarrow\quad
               \mu(i)=s.
\]
If $i$'s first choice is $\emp$, MB requires that $i$ remain unassigned, as
does individual rationality. A mechanism satisfies MB if its
assignment satisfies MB at every preference profile.
\end{definition}

MB and strategy-proofness together provide individual guarantees to a student at schools that are not her first choice. If $r_s(i)\leq q_s$, $i$ must receive $s$ or an alternative she prefers to $s$, since she can obtain $s$ by ranking it first.

How do we extend MB to a group of students? Suppose each
member of a group $T$ of students applies to her first choice. For every
$i\in T$ and her first choice $s$, we ask the following: Excluding members of $T$ whose first choices are different from $s$, is $i$ within quota at $s$?

\begin{definition}[Top fair set, \citealp{RTZ}]\label{def:tfs}
A nonempty set $T\subseteq I$ is a \emph{top fair set} (TFS) at
$(\succ,q;P)$ if, for every student $i\in T$ and her first choice $s \in S$,
\begin{equation}\label{eq:tfs}
 r_s(i)-\big|\{j\in T:j\succ_s i,\ t_j(P)\ne s\}\big|\leq q_s.
\end{equation}
A student $i \in T$ whose first choice is $\emp$ satisfies the condition automatically.
\end{definition}

If the members of a TFS apply to their first choices and
every school accepts applicants in priority order up to
its quota, each member is admitted, regardless of where
the other students apply. These admissions are compatible
with stability, regardless of the preferences of the
other students.

\begin{definition}[Generalized mutual best]\label{def:gmb}
An assignment $\mu$ satisfies \emph{generalized mutual best} (GMB)
at $(\succ,q;P)$ if, for every $i$,
\begin{equation}\label{eq:first}
 i\text{ belongs to a TFS at }(\succ,q;P)
 \quad\Longrightarrow\quad \mu(i)=t_i(P).
\end{equation}
A mechanism satisfies GMB if its assignment satisfies GMB at
every preference profile.\footnote{The union of any two TFSs is itself a TFS \citep{RTZ}. Thus,
	whenever a TFS exists, there is a unique maximal TFS, and
	GMB's first-choice guarantees are jointly feasible.}
\end{definition}

When priorities are intended to govern admission, mutual best is a minimal requirement for a school choice mechanism: centralizing admissions should not deprive a student of a first choice she could guarantee by applying directly to that school. The same argument applies to a group of students who, by applying to their respective first choices, can all guarantee admission regardless of where the other students apply. Such a group constitutes a TFS. GMB merely requires that the mechanism respect these collectively guaranteed first choices; it imposes no further restriction on how the remaining students are assigned.

The next example shows that GMB can impose nontrivial restrictions even when MB imposes none, and that group guarantees are not in general based on trading cycles.

\begin{example}\label{ex:cycle}
School $a$ has two seats, and $b$ and $c$ have one seat each.
At each school $s$, the first $q_s$ students are in boldface.
The row below the priority lists presents the students who rank
each school first. We use the same convention throughout.
\[
\renewcommand{\arraystretch}{.8}
\begin{array}{ccc|cccc}
\succ_a&\succ_b&\succ_c&P_1&P_2&P_3&P_4\\\hline
\B1&\B4&\B4&b&b&c&a\\
\B2&2&3&a&a&a&b\\
3&1&2&c&c&b&c\\
4&3&1&\emp&\emp&\emp&\emp\\\cline{1-3}
4&1,2&3
\end{array}
\]
Students 2, 3 and 4 form a TFS. To see this, simply note that the only outsider, student 1, cannot exclude any member of the TFS from her first choice by priority.

This is the only TFS. Student 1 cannot belong to a TFS since 2
also ranks $b$ first and has higher priority there. Likewise, a TFS containing either 2 or 3 must include 4, and one containing 4 must
include both 2 and 3. Thus MB imposes no restriction,
while GMB requires that 2 receive $b$, 3 receive $c$ and 4 receive $a$.

Let each student point to her first choice and each school
$s$ to its first $q_s$ students. The two cycles in this
graph involve 4 and either 1 or 2. In either case, the
other student and 3 can exclude 4 from $a$. Thus neither
pair constitutes a TFS. In contrast, the admission of 4
within the TFS $\{2,3,4\}$ relies on both 2 and 3 applying
elsewhere. Such interdependence among students is not in
general captured by trading cycles.
\end{example}

The requirements for a TFS are demanding: every member must
be admitted even if all outsiders compete for her first choice.
A TFS may therefore fail to exist, in which case GMB imposes
no restriction.

\begin{example}\label{ex:noTFS}
Each school has one seat. The priority lists below form a
cycle in the sense of \citet{Ergin}.
\[
\renewcommand{\arraystretch}{.8}
\begin{array}{cc}
\succ_a&\succ_b\\\hline
\B1&\B3\\
2&1\\
3&2\\\hline
2,3&1
\end{array}
\]
There is no TFS. Student 3 cannot belong to a TFS since 2 also
ranks $a$ first and has higher priority there. Consequently, 1
cannot belong to a TFS since 3 has higher priority at $b$.
This in turn excludes 2, since 1 has higher priority at $a$.
GMB therefore imposes no restriction, regardless of how the
students rank their remaining alternatives.
\end{example}

\section{Generalized mutual best: An impossibility result}\label{sec:main}

As a group guarantee, GMB is compatible with strategy-proofness, as DA satisfies both, and it is compatible with Pareto efficiency, as the Boston mechanism satisfies both. However, as the following result shows, GMB is not compatible with the two properties together. 

\let\proofmedskip\medskip
\renewcommand{\medskip}{\Needspace{3\baselineskip}\proofmedskip}
\begin{theorem}\label{thm:main}
For some priority structure, no Pareto efficient and strategy-proof mechanism satisfies generalized mutual best.
\end{theorem}

\begin{proof}
Let $I=\{1,\ldots,8\}$ and $S=\{a,b,c,d,e,f,g,h\}$. Schools $d$ and $e$
have two seats each, and all other schools have one seat each. Consider the
following priorities and preferences.
\[
\setlength{\arraycolsep}{5pt}
\renewcommand{\arraystretch}{.82}
\begin{array}{@{}cccccccc|cccccccc@{}}
\succ_a&\succ_b&\succ_c&\succ_d&\succ_e&\succ_f&\succ_g&\succ_h&
P_1&P_2&P_3&P_4&P_5&P_6&P_7&P_8\\\hline
\B1&\B1&\B7&\B3&\B6&\B2&\B8&\B8&d&a&a&b&g&h&h&e\\
2&2&3&\B5&\B4&6&7&7&a&x_2&x_3&e&d&x_6&x_7&h\\
3&3&2&1&8&7&6&6&\emp&\emp&\emp&\emp&\emp&\emp&\emp&\emp\\
 &4& & & & &5&\\\cline{1-8}
2,3&4&-&1&8&-&5&6,7
\end{array}
\]
Complete the priority lists arbitrarily and keep them fixed. Each
student ranks the remaining schools below $\emp$ in arbitrary order.

We call 2 and 3 the applicants for $a$, and 6 and 7 the applicants for
$h$. For $i\in\{2,3,6,7\}$, let $x_i$ denote student $i$'s second choice.
These choices vary independently over
\[
 x_2\in\{b,c,f\},\quad x_3\in\{b,c,d\},\qquad
 x_6\in\{e,f,g\},\quad x_7\in\{c,f,g\}.
\]
The displayed problem is symmetric under the relabeling $i\leftrightarrow (9-i)$ and the interchange of school pairs $(a,h)$, $(b,g)$, $(c,f)$, and $(d,e)$.

Suppose that a Pareto efficient and strategy-proof mechanism satisfies GMB.

\medskip
\noindent\textbf{Step 1.} \emph{Individual and group guarantees.}

\noindent Fix any profile in the table. Each of students 1, 4, 5 and 8
is among the first $q_s$ students at her second choice $s$. Thus, by MB, she can guarantee $s$ by ranking it first.

\autoref{tab:guarantees} below lists the possible second choices of the four applicants
for $a$ and $h$. In each case, by ranking the indicated second choice first, the student belongs to a TFS and hence, by GMB, obtains that school. On the left, she constitutes a TFS by 
herself. On the right, she belongs to the TFS in the last column. For instance, if either of 2 or 3 ranks $b$ first, $\{1,2,3\}$ is a TFS and hence she obtains $b$.
\refstepcounter{table}\label{tab:guarantees}
\begin{center}
	Table \thetable: Second-choice guarantees
\end{center}
\[
\renewcommand{\arraystretch}{.86}
\begin{array}{cc|ccc}
	\multicolumn{2}{c|}{\text{Individual guarantee}}&
	\multicolumn{3}{c}{\text{Group guarantee}}\\ \hline
	\text{Student}&\text{School}&\text{Student}&\text{School}&\text{A TFS}\\\hline
	2&f&6\text{ or }7&f&\{1,2,5,6,7,8\}\\
	3&d&6\text{ or }7&g&\{6,7,8\}\\\hline
	6&e&2\text{ or }3&b&\{1,2,3\}\\
	7&c&2\text{ or }3&c&\{1,2,3,4,7,8\}
\end{array}
\]
Thus, by GMB and strategy-proofness, \emph{each student receives her first or second choice.}

\noindent\textbf{Step 2.} \emph{{Incompatible second-choice assignments for applicants to $a$ and $h$.}}

\noindent Student 1 must receive $d$. Otherwise she receives $a$ by Step~1.
If $d$ has a vacancy, 1 can move there. If $d$ is full, its occupants
must be 3 and 5 by individual rationality, and 1 and 3 can both gain by exchanging $a$ and $d$. Pareto efficiency rules out both possibilities.
Similarly, 8 receives $e$. 

Thus, by Pareto efficiency, either 2 or 3 receives $a$, and either 6 or 7 receives $h$. Take any $i\in \{2,3\}$ and $j\in \{6,7\}$. If their respective second choices $x_i$ and $x_j$ are those listed for them in the same row of \autoref{tab:guarantees}, then $i$ and $j$ cannot both receive their second choices.

Indeed, in the first and fourth rows, the two applicants would need
the same seat. In the second row, if 3 receives $d$, then 1 and 3
fill $d$. Thus 5 must receive $g$, so neither 6 nor 7 can receive $g$.
The third row follows by symmetry.

\medskip
\noindent\textbf{Step 3.} \emph{The recipient of $a$ depends only on
$(x_6,x_7)$, and the recipient of $h$ only on $(x_2,x_3)$.}

\noindent Fix $(x_6,x_7)$. By Step~2, if $a$ changes hands when 2 alone
changes her second choice, she receives $a$ at exactly one of the
two profiles. At the other, she can obtain $a$ by changing her report,
contrary to strategy-proofness. The same argument applies to 3. Thus,
changing $x_2$ and $x_3$ one at a time leaves the recipient of $a$
unchanged. The argument for $h$ is the same.

\noindent\textbf{Step 4.} \emph{The contradiction.}

\noindent Consider $(x_2,x_3,x_6,x_7)=(f,d,e,c)$. Let $i$ and $j$ be the
students who miss $a$ and $h$, respectively.

Fix $(x_2,x_3)=(f,d)$ and compare $x_j=f$ with $x_j=g$. By Step~3,
$j$ misses $h$ in both cases. Applying Step~2 to the first two rows
of \autoref{tab:guarantees}, we see that when $j$ takes $f$, 2 must receive
$a$, and when she takes $g$, 3 must receive $a$. Neither conclusion depends
on the second choice of the other applicant for $h$. By Step~3, both conclusions
hold whatever 2 and 3 rank second.

Fix $(x_6,x_7)=(e,c)$ and apply the same argument to the last
two rows. Whatever the other three applicants rank second,
6 receives $h$ if $x_i=b$ and 7 receives $h$ if $x_i=c$.

Now choose $x_i$ so that $j$ receives $h$, and $x_j$ so that $i$
receives $a$. The other two applicants for $a$ and $h$ must receive
their second choices, whatever they rank second. Choose their second choices as in a row of \autoref{tab:guarantees} that lists both applicants. By Step~2, they cannot both receive their second choices, a contradiction.
\end{proof}

The impossibility arises even before any recursive removal
takes place: the first-choice guarantees of groups of
students in the given problem alone are already too
demanding. This reveals a fundamental limitation of
extending the recursive approach to mechanism design
based on ownership rights to that based on priorities. In particular, the TTC mechanism \citep{AS}, Clinch and Trade and First Clinch and Trade \citep{Morrill}, and Equitable Top Trading Cycles \citep{HK} all fail to satisfy GMB on the priority structure in \autoref{thm:main}.

We now return to the question raised in the introduction:
whose priority must a Pareto efficient and strategy-proof
mechanism violate?

\begin{corollary}\label{cor:envy}
	On the priority structure in \autoref{thm:main}, every Pareto
	efficient and strategy-proof mechanism yields, at some preference
	profile, an assignment in which a member of a TFS has justified
	envy at her first choice.
\end{corollary}

\begin{proof}
	By \autoref{thm:main}, at some preference profile, the mechanism's assignment, denoted by $\mu$, does not assign some member of a TFS $T$ to her first choice. Let each outsider of $T$ be kept by her assigned school at $\mu$, and after that, let each member of $T$ apply to her first choice. Then by the Pareto efficiency of $\mu$, the applications must exclude, by priority, some student from some school $s$. By the definition of TFS, the excluded student must be an outsider. Thus some member who ranks $s$ first but is not assigned
	to $s$ has justified envy toward an excluded outsider.
\end{proof}

While the preceding corollary concerns justified envy by individual students, our impossibility result also bears on coalitional blocking. Since every assignment in the core of \citet{RTZcore} is Pareto efficient and satisfies GMB, \autoref{thm:main} rules out a strategy-proof selection from the core on some priority structures.

On any priority structure on which DA is Pareto inefficient, every
Pareto efficient and strategy-proof mechanism makes some student
worse off than under DA at some profile \citep{APR,Kesten,AM}.%
\footnote{In particular, efficiency-adjusted DA with full consent
\citep{Kesten,TY} is then manipulable.} Our result strengthens this conclusion on some many-to-one priority structures: every such mechanism makes some student protected by GMB worse off than under DA at some profile.

A different question is whether an efficient and strategy-proof
mechanism can preserve the entire DA assignment whenever that
assignment is Pareto efficient. \citet[Proposition~1]{Kesten}
gives a negative answer in general. \citet[Theorem~2]{Ehlers}
shows that the answer is negative on every priority structure
on which DA is Pareto inefficient. This requirement protects the
whole assignment on selected profiles, whereas GMB protects
selected students at every profile. 

We defer further discussion of \autoref{thm:main} to \autoref{sec:discussion} and conclude this section with a few remarks.

\begin{remark}\label{rm:efficiency}
	The conflict with efficiency in \autoref{thm:main} is particularly
	strong. On the priority structure in its proof, every strategy-proof
	mechanism satisfying GMB yields, at some profile, an assignment in
	which either a student misses her first choice despite a vacancy
	there, or two students can both obtain their first choices by
	exchanging seats. In the latter case, the exchange creates
	justified envy: for instance, when 1 and 3 exchange $a$ and $d$,
	student 2 has justified envy at $a$. Thus, the impossibility persists even if we rule out only these two forms of inefficiency.
\end{remark}

\begin{remark}\label{rm:all}
\autoref{thm:main} also holds when every student finds all schools
acceptable. Simply move $\emp$ to the bottom of each list. The
reports in Step~1 remain admissible and yield the same top fair
sets. Thus each student still receives her first or second choice.
\end{remark}

\begin{remark}\label{rm:quotas}
Capacity expansion can destroy the existence of a Pareto efficient
and strategy-proof mechanism satisfying GMB. Consider the priority
lists in the proof of \autoref{thm:main}, with unit quotas at all
schools. The TTC mechanism then satisfies GMB \citep{RTZcore}.
Increasing the quotas at $d$ and $e$ from one to two, keeping the
priority lists fixed, destroys existence.
\end{remark}

\section{Iterative mutual best: An impossibility result}\label{sec:clinch}

\autoref{thm:main} shows that extending mutual best from individuals to groups is too demanding if we insist on Pareto efficiency and strategy-proofness. MB itself, however, is compatible with both properties, as shown by the TTC mechanism. Can we respect individual guarantees not only in the given problem but also iteratively, as new guarantees arise when students leave with their seats?

A student $i$ can \emph{clinch} $s$ if she ranks $s$ first and
$r_s(i)\leq q_s$. We allow $i$ to clinch $\emp$ if she ranks it
first. Let a student clinch her first choice, remove her together
with her seat, if any, and repeat until no student can clinch.
We call this procedure \emph{iterative clinching}.\footnote{The order of clinching is immaterial, since a student who can clinch can still do so after another student clinches.} A mechanism \emph{extends iterative clinching} if, at every preference profile, it keeps all the assignments so determined. Clearly, every such mechanism satisfies MB.

Why let a student trade her priority at one school for a school seat
she can already guarantee by herself? This idea is incorporated in \citet{Kesten2004}'s earlier version
of Equitable Top Trading Cycles \citep{HK}, in the form of
self-cycles, and in \citet{Morrill}'s Clinch and Trade. The latter mechanism exhausts iterative clinching before any trading
and is Pareto efficient and strategy-proof
\citep[Proposition~1]{Morrill}. Thus such an extension of iterative clinching always exists. 

A mechanism is \emph{group strategy-proof} if no coalition can change its reports so that all its members are weakly better off and at least one is strictly better off, holding the other reports fixed. A mechanism is \emph{non-bossy} if a student cannot change another student's assignment by changing her report while keeping her own assignment. As shown in \citet{Papai} and \citet{Takamiya}, a mechanism is group strategy-proof if and only if it is strategy-proof and non-bossy.\footnote{Although this result is established for one-to-one allocation problems, its argument does not rely on unit quotas
	and also applies to school choice problems.} 

Clinch and Trade is bossy and hence not group strategy-proof. Can we respect mutual best iteratively while retaining group strategy-proofness?

\begin{theorem}\label{thm:clinch}
	For some priority structure, every strategy-proof extension of iterative clinching is bossy, and hence is not group strategy-proof.
\end{theorem}

\begin{proof}
Let $I=\{1,2,3,4\}$, $S=\{a,b\}$ and $q=(1,2)$.
Suppose that there exists a group strategy-proof extension
$\varphi$ of iterative clinching. Consider the following
priorities and preferences. 
\[
\renewcommand{\arraystretch}{.8}
\begin{array}{cc|cccc}
\succ_a&\succ_b&P_1&P_2&P_3&P_4\\\hline
\B1&\B3&b&a&a&a\\
2&\B4&a&\emp&b&b\\
3&1&\emp&b&\emp&\emp\\
4&2\\\cline{1-2}
2,3,4&1
\end{array}
\]
Student 1 can obtain $a$ by ranking it first. Similarly, 3 and 4
can each obtain $b$ by ranking it first. Thus, MB and
strategy-proofness imply individual rationality and the following individual guarantees: at every preference profile $P$,
\begin{equation}\label{eq:mb-guarantees}
	\varphi(P)(1)R_1 a,\qquad \varphi(P)(3)R_3 b,\qquad
	\varphi(P)(4)R_4 b.
\end{equation}

\medskip

\noindent\textbf{Claim.} At the displayed profile, and at
either profile obtained by changing the preference of one
of 3 and 4 to $(b,a,\emp)$, 1 receives $b$.

\smallskip
\noindent\textit{Proof of the claim.}
Suppose that 1 receives $a$ at the displayed profile.
Then both 3 and 4 receive $b$, and 2 is unassigned.
Let 1 report $(b,\emp,a)$ and 2 report $(\emp,a,b)$,
keeping the reports of 3 and 4 unchanged.
By group strategy-proofness and individual rationality,
1 must be unassigned. If 1 instead ranks $\emp$ first,
3 clinches $a$. By non-bossiness, 3 receives $a$
under the joint misreport by 1 and 2.

Similarly, let 3 report $(a,\emp,b)$ and 2 report
$(\emp,a,b)$, keeping the reports of 1 and 4 unchanged.
By group strategy-proofness and individual rationality,
3 must be unassigned. If 3 instead ranks $\emp$ first,
1 clinches $b$. By non-bossiness, 1 receives $b$
under the joint misreport by 2 and 3.

Now let 1, 2 and 3 jointly make the above misreports.
Holding the misreports of 2 and 3 fixed, 1 can obtain
$b$ by reverting to her original report. Similarly,
holding the misreports of 1 and 2 fixed, 3 can obtain
$a$ by reverting to her original report. By
strategy-proofness, 1 receives $b$ and 3 receives $a$
under the joint misreport. Both strictly gain while 2
remains unassigned, contradicting group strategy-proofness.

The same argument applies if either 3 or 4 ranks $b$
first, with the student ranking $a$ first participating
in the joint misreport. In particular, when 1 and 2
leave, the student ranking $b$ first clinches $b$,
and the other clinches $a$. \hfill$\square$

\medskip
Let $i\in\{3,4\}$ be the student who receives $a$ at the
displayed profile $P$, and let $j$ be the other.
Thus $j$ receives $b$ and 2 is unassigned.

Let $Q$ be the profile obtained from $P$ by having $j$
report $(a,\emp,b)$. By strategy-proofness and individual
rationality, $j$ is unassigned at $Q$. If $j$ instead
ranks $\emp$ first, 1 clinches $b$, 2 clinches $a$,
and $i$ receives the other seat at $b$. By non-bossiness,
$i$ receives $b$ at $Q$.

Starting from $Q$, let $i$ and $j$ jointly misreport:
$i$ reports $(b,a,\emp)$ and $j$ reports $(a,b,\emp)$.
By the claim, 1 receives $b$. Since $i$ clinches $b$,
\eqref{eq:mb-guarantees} implies that $j$ receives $a$.
Thus $i$ keeps her assignment while $j$ strictly gains,
contradicting group strategy-proofness.
\end{proof}

While \autoref{thm:main} identifies a conflict between
group guarantees, Pareto efficiency and strategy-proofness,
\autoref{thm:clinch} identifies a conflict between iterative
individual guarantees and group strategy-proofness alone.
The latter conflict arises before we impose any requirement
on how the remaining seats are allocated. The proof illustrates why: whether a student can clinch
a seat may depend on the report of another student
who ultimately takes no seat. Yet non-bossiness requires
the assignments of other students to remain unchanged
when this student's report changes without affecting
her own assignment. 

\begin{remark}\label{rm:fct}
	Unlike iterative mutual best, MB is compatible with
	Pareto efficiency and group strategy-proofness, as shown
	by \citet{Morrill}'s First Clinch and Trade
	(\citealp[Proposition~2]{Morrill}). This mechanism allows
	a student to clinch a seat only if her original priority
	rank is within the school's original quota. Thus the
	departure of other students does not make additional
	students eligible to clinch. It is precisely the iterative
	extension of MB that gives rise to the incompatibility
	in \autoref{thm:clinch}.
\end{remark}

\begin{remark}\label{rm:resources}
	Capacity expansion can make a student worse off under
	any Pareto efficient and strategy-proof extension of
	iterative clinching. At the displayed profile in the proof
	of \autoref{thm:clinch}, Pareto efficiency requires that 1
	receive $b$; otherwise, 1 and 3 could both obtain their
	first choices by exchanging seats. Thus one of 3 and 4
	receives $a$. Now increase the quota of $b$ from two to
	three, keeping everything else unchanged. Student 1 can
	clinch $b$, after which 2 clinches $a$ and both 3 and 4
	receive $b$. The student who originally receives $a$
	therefore loses her first choice.
\end{remark}

\section{Discussion}\label{sec:discussion}

\subsection{Recursive mechanisms based on priorities}

The TFS algorithm of \citet{RTZ} iteratively assigns the
members of a TFS their first remaining choices and removes
them together with their seats. The procedure stops when
no students remain or when the remaining problem admits
no TFS. The order of removal of TFSs is immaterial.
On a given priority structure, the TFS algorithm produces
a complete assignment at every preference profile if and
only if DA is Pareto efficient, in which case the two
procedures coincide. With unit quotas, the TTC mechanism
extends the TFS algorithm on every priority structure
\citep{RTZcore}.

These results suggest a natural direction for the design
of Pareto efficient and strategy-proof mechanisms. Can we
weaken the notion of a TFS so that a group can always be
identified and assigned their first remaining choices?
A new class of recursive mechanisms might then be
constructed based on priorities, much as trading
mechanisms are constructed based on ownership rights
\citep{Papai,PU}. Such a procedure would be Pareto
efficient if it produced a complete assignment at every
preference profile.

A natural requirement for such a generalization is that
every TFS remain eligible for removal and that the order
of removal be immaterial. The resulting mechanism would
satisfy GMB, since we could remove any TFS in the given
problem first. \autoref{thm:main} therefore rules out a Pareto efficient
and strategy-proof extension of the TFS algorithm on
some priority structures.

Alternatively, we might give up the removal of TFSs in
general and require only that singleton TFSs be removed
whenever they arise. While this requirement is compatible
with Pareto efficiency and strategy-proofness,
\autoref{thm:clinch} shows that it is incompatible in
general with group strategy-proofness even in the absence
of an efficiency requirement. Thus the difficulty in
relying on admission guarantees to construct recursive
mechanisms is not confined to the admission of groups
of students.

\subsection{Justified envy minimality}

Fix a priority structure. Among Pareto efficient and
strategy-proof mechanisms, a mechanism is \emph{justified envy
minimal} if no other such mechanism eliminates an instance of
justified envy at some profile without introducing a new one
at any profile \citep{ACPRT}. With unit quotas, both TTC and TTC
with compensation are justified envy minimal
\citep{ACPRT,HT,DE}.

Justified envy minimality does not distinguish whose priority is violated. \autoref{cor:envy} shows that even eliminating justified envy at the first choices of TFS members is incompatible with Pareto efficiency and strategy-proofness on some priority structures. 

A similar observation applies to iterative clinching.
By \autoref{thm:clinch}, on some priority structures,
every individually rational, nonwasteful and group
strategy-proof mechanism gives rise, at some profile,
to justified envy by a student at a school that she can
clinch in the course of iterative clinching. To see this, consider the first clinch whose assignment is
not preserved by the mechanism. By individual rationality, she
must have clinched a school $s\ne\emp$. Given the earlier
assignments, she prefers $s$ to her new assignment. By
nonwastefulness, all remaining seats at $s$ are filled, and
since she can clinch $s$, she outranks at least one recipient.
She therefore has justified envy at $s$.

\bigskip
\setlength{\bibsep}{1pt}
\hypersetup{urlcolor=black}


\begin{thebibliography}{99}
\small
\bibitem[Abdulkadiro\u{g}lu et al.(2020)]{ACPRT}
A. Abdulkadiro\u{g}lu, Y.-K. Che, P. A. Pathak, A. E. Roth, O. Tercieux
(2020), \href{https://doi.org/10.1257/aeri.20190307}{Efficiency,
justified envy, and incentives in priority-based matching},
\emph{American Economic Review: Insights}, 2, 425--442.

\bibitem[Abdulkadiro\u{g}lu and S\"onmez(2003)]{AS}
A. Abdulkadiro\u{g}lu, T. S\"onmez (2003),
\href{https://doi.org/10.1257/000282803322157061}{School choice:
A mechanism design approach}, \emph{American Economic Review}, 93, 729--747.

\bibitem[Abdulkadiro\u{g}lu et al.(2009)]{APR}
A. Abdulkadiro\u{g}lu, P. A. Pathak, A. E. Roth (2009),
\href{https://doi.org/10.1257/aer.99.5.1954}{Strategy-proofness versus
efficiency in matching with indifferences: Redesigning the NYC high
school match}, \emph{American Economic Review}, 99, 1954--1978.

\bibitem[Alva and Manjunath(2019)]{AM}
S. Alva, V. Manjunath (2019),
\href{https://doi.org/10.1016/j.jet.2019.01.004}{Strategy-proof
Pareto-improvement}, \emph{Journal of Economic Theory}, 181, 121--142.

\bibitem[Balinski and S\"onmez(1999)]{BS}
M. Balinski, T. S\"onmez (1999),
\href{https://doi.org/10.1006/jeth.1998.2469}{A tale of two mechanisms:
Student placement}, \emph{Journal of Economic Theory}, 84, 73--94.

\bibitem[Do\u{g}an and Ehlers(2022)]{DE}
B. Do\u{g}an, L. Ehlers (2022),
\href{https://doi.org/10.1257/mic.20200148}{Robust minimal instability
of the top trading cycles mechanism}, \emph{American Economic Journal:
Microeconomics}, 14, 556--582.

\bibitem[Dubins and Freedman(1981)]{DF}
L. E. Dubins, D. A. Freedman (1981),
\href{https://www.jstor.org/stable/2321753}{Machiavelli and the
Gale-Shapley algorithm}, \emph{American Mathematical Monthly},
88, 485--494.

\bibitem[Ehlers(2026)]{Ehlers}
L. Ehlers (2026), Why is deferred acceptance (almost) always implemented
in non-manipulable school choice? Working paper, May 12.

\bibitem[Ergin(2002)]{Ergin}
H. I. Ergin (2002),
\href{https://doi.org/10.1111/j.1468-0262.2002.00447.x}{Efficient
resource allocation on the basis of priorities}, \emph{Econometrica},
70, 2489--2497.

\bibitem[Gale and Shapley(1962)]{GS}
D. Gale, L. S. Shapley (1962),
\href{https://doi.org/10.1080/00029890.1962.11989827}{College
admissions and the stability of marriage}, \emph{American
Mathematical Monthly}, 69, 9--15.

\bibitem[Hakimov and Kesten(2018)]{HK}
R. Hakimov, O. Kesten (2018),
\href{https://doi.org/10.1111/iere.12335}{The equitable top trading
cycles mechanism for school choice}, \emph{International Economic
Review}, 59, 2219--2258.

\bibitem[Hong and Tang(2022)]{HT}
J. Hong, Q. Tang (2022), \href{https://doi.org/10.2139/ssrn.3685785}{A
justified envy minimal variation of the top trading cycles mechanism},
Working paper.

\bibitem[Kesten(2004)]{Kesten2004}
O. Kesten (2004), Student placement to public schools in US:
Two new solutions, Working paper, University of Rochester.

\bibitem[Kesten(2010)]{Kesten}
O. Kesten (2010), \href{https://doi.org/10.1162/qjec.2010.125.3.1297}{School
choice with consent}, \emph{Quarterly Journal of Economics}, 125, 1297--1348.

\bibitem[Morrill(2015)]{Morrill}
T. Morrill (2015), \href{https://doi.org/10.1007/s00199-014-0820-4}{Two
simple variations of top trading cycles},
\emph{Economic Theory}, 60, 123--140.

\bibitem[P\'apai(2000)]{Papai}
S. P\'apai (2000), \href{https://doi.org/10.1111/1468-0262.00166}{Strategyproof
assignment by hierarchical exchange}, \emph{Econometrica}, 68, 1403--1433.

\bibitem[Pycia and \"Unver(2017)]{PU}
M. Pycia, M. U. \"Unver (2017), \href{https://doi.org/10.3982/TE2201}{Incentive
compatible allocation and exchange of discrete resources},
\emph{Theoretical Economics}, 12, 287--329.

\bibitem[Rong et al.(2020)]{RTZ}
K. Rong, Q. Tang, Y. Zhang (2020),
\href{https://doi.org/10.1016/j.jet.2020.105014}{On stable and efficient
mechanisms for priority-based allocation problems}, \emph{Journal of Economic Theory},
187, 105014.

\bibitem[Rong et al.(2024)]{RTZcore}
K. Rong, Q. Tang, Y. Zhang (2024),
\href{https://doi.org/10.1007/s00199-023-01507-y}{The core of school
choice problems}, \emph{Economic Theory}, 77, 783--800.

\bibitem[Roth(1982)]{Roth}
A. E. Roth (1982), \href{https://doi.org/10.1287/moor.7.4.617}{The
economics of matching: Stability and incentives}, \emph{Mathematics
of Operations Research}, 7, 617--628.

\bibitem[Svensson(1999)]{Svensson}
L. G. Svensson (1999), Strategy-proof allocation of indivisible goods,
\emph{Social Choice and Welfare} 16, 557--567.

\bibitem[Takamiya(2001)]{Takamiya}
K. Takamiya (2001),
\href{https://doi.org/10.1016/S0165-4896(00)00062-7}{Coalition strategy-proofness and monotonicity in Shapley--Scarf housing markets},
\emph{Mathematical Social Sciences} 41, 201--213.

\bibitem[Tang and Yu(2014)]{TY}
Q. Tang, J. Yu (2014),
\href{https://doi.org/10.1016/j.jet.2014.10.002}{A new perspective on
Kesten's school choice with consent idea}, \emph{Journal of Economic
Theory}, 154, 543--561.

\end{thebibliography}
\end{document}